\documentclass[10pt,
 prd,
 twocolumn,
 superscriptaddress,
 numerical,
 showpacs,
 amsmath,amssymb,
 aps,
 nofootinbib,
 longbibliography,
 floatfix
]{revtex4-1}

\usepackage{bm}
\usepackage{bbm}
\usepackage{bbold}
\usepackage{cancel}
\usepackage{pifont} 
\usepackage{slashed}
\usepackage{verbatim}
\usepackage{multirow}
\usepackage{graphicx}
\usepackage{combelow} 
\usepackage{mathtools}
\usepackage[normalem]{ulem}
\usepackage[usenames,dvipsnames,svgnames,table]{xcolor}
\usepackage[colorlinks=True,linkcolor=blue,citecolor=blue,urlcolor=blue]{hyperref}

\usepackage{hyperref}
\hypersetup{
    colorlinks=true,
    linkcolor=red,
    filecolor=magenta,      
    urlcolor=blue,
    citecolor = teal,
}

\definecolor{purple}{rgb}{0.8,0,0.6}

\newcommand{\changeq}[3]{{\color{red} \ifmmode\text{\sout{\ensuremath{#1}}}\else\sout{#1}\fi}{\color[rgb]{0.56,0.0,1.0} #2}{\color{blue}[#3]}}

\allowdisplaybreaks

\begin{document}
\title{Relating negative moment of inertia and phase structure of vortical gluon plasma}

\author{V.~V.~Braguta} 
\email{vvbraguta@theor.jinr.ru}
\affiliation{Bogoliubov Laboratory of Theoretical Physics, Joint Institute for Nuclear Research, Dubna, 141980, Russia}

\author{M.~N.~Chernodub}
\email{maxim.chernodub@univ-tours.fr}
\affiliation{Institut Denis Poisson CNRS UMR 7013, Universit\'e de Tours, Universit\'e d'Orl\'eans, Tours, 37200, France}

\author{E.~I.~Eremeev}
\email{eremeev.ei@phystech.edu}
\affiliation{Moscow Institute of Physics and Technology, Dolgoprudny, 141700, Russia}

\author{A.~A.~Roenko}
\email{roenko@theor.jinr.ru}
\affiliation{Bogoliubov Laboratory of Theoretical Physics, Joint Institute for Nuclear Research, Dubna, 141980, Russia}

\date{\today}

\begin{abstract}
Numerical simulations have revealed that rotating gluon plasma possesses several remarkable features, such as the increase of the critical deconfinement temperature with rotation, the emergence of an unusual inhomogeneous phase that defies the Tolman-Ehrenfest picture, and the presence of a negative moment of inertia in a finite, but phenomenologically relevant range of temperatures above the deconfinement transition. We show that all these properties are interconnected to each other. We analytically relate the curvature of the deconfining transition in the rotating gluon medium to the discontinuity of the specific moment of inertia and the latent heat at the first order Yang-Mills phase transition and then confirm the validity of our formula numerically. Generalizations of this formula to a crossover transition in QCD and a second-order phase transition are presented. We further interpret the exotic behavior of rotating plasma as a manifestation of an effective negative centrifugal force acting on gluons and quarks in the temperature range where the moment of inertia is negative.
\end{abstract}

\date{\today}

\maketitle
\section{Introduction}

Noncentral heavy-ion collisions create highly vortical quark-gluon plasma that carries large angular momentum~\cite{STAR:2007ccu, STAR:2017ckg}. This experimental observation has ignited significant interest in the theoretical community to explore the properties of the strongly interacting medium of quarks and gluons subjected to high vorticity~\cite{Becattini:2021wqt}, summarized in the extensive reviews on the influence of rotation on spin polarization~\cite{Huang:2020dtn, Becattini:2022zvf, Becattini:2024uha, Niida:2024ntm} and transport effects~\cite{Fukushima:2018grm, Bzdak:2019pkr, Hidaka:2022dmn}.

On general grounds, one can also expect that the vorticity substantially affects the thermodynamic properties and the phase structure of QCD~\cite{Chen:2021aiq}. There were intensive efforts to understand the effect of global rotation on the thermal QCD phase transition within the scope of effective infrared models~\cite{Chen:2015hfc, Jiang:2016wvv, Chernodub:2016kxh, Wang:2018sur, Sun:2023yux, Gaspar:2023nqk, Chen:2023cjt, Singha:2024tpo, Sun:2024anu, Chen:2024tkr,  Jiang:2024zsw, Singha:2025zvh, Morales-Tejera:2025qvh, Du:2026hcr, Li:2026pkd} and lattice gauge theories in the strong coupling regime~\cite{Wang:2025mmv, Fukushima:2025hmh}, as well as numerical first-principle simulations that were initiated in Ref.~\cite{Yamamoto:2013zwa}. Since the primary nonperturbative properties are underlined by the dynamics of gluons, a significant effort in lattice simulations has been devoted to the investigation of pure gluonic matter in Yang-Mills theory~\cite{Braguta:2020biu, Braguta:2021jgn, Braguta:2023kwl, Braguta:2023yjn, Braguta:2023tqz, Braguta:2023iyx, Braguta:2024zpi, Braguta:2025yud, Ding:2026gtv}, followed by more complicated simulations in lattice QCD with dynamical fermions~\cite{Braguta:2022str, Yang:2023vsw, Yang:2026bzt, Braguta:2026ofc}.

Lattice calculations of the phase diagram revealed a puzzling difference between the results of the first-principle numerical simulations and the predictions of most of the effective analytical models. The difference can be understood from a simple thermodynamic argument that dates back to the early works of Tolman and Ehrenfest, who noticed that heat has weight~\cite{Tolman:1930ona, Tolman:1930zza}. The Tolman–Ehrenfest (TE) law relates the local kinetic temperature of a system in global thermal equilibrium to the gravitational redshift. In our particular case of a rigidly rotating ensemble of particles, this law states that as the distance from the axis of rotation increases, the thermal excitations in a rotating medium experience a blue shift due to a centrifugal force. As a result, the local kinetic temperature $T_{\mathrm{loc}}$ of a medium rotating rigidly with angular velocity $\Omega$ acquires the following dependence on the radial distance $r$ from the rotation axis:
\begin{align}
  T_{\mathrm{loc}}(\Omega r) = \frac{T_0}{\sqrt{1 - \Omega^2 r^2}}
  = T_0\left(1 + \frac{\Omega^2r^2}{2}\right) + \dots \,,
  \label{eq_local_TE}
\end{align}
where $T_0$ is the temperature at the axis of rotation ($r = 0$) and higher-order $O\bigl((\Omega r)^4 \bigr)$ corrections are shown by the ellipsis. In order to respect the causality, the maximal radius of the rigidly rotating body in the direction transverse to the rotation axis should not exceed the radius of the light cylinder, $r < 1/\Omega$. The last relation in Eq.~\eqref{eq_local_TE} corresponds to slowly rotating systems, $\Omega r \ll 1$, which are studied on the lattice. 

\vskip 1mm

There are three puzzles found in numerical simulations.

\vskip 1mm

{\bf Puzzle 1.} 
One can characterize the global response of the (quark-)gluon plasma to rotation by averaging a local observable, such as an order parameter, over a cross section perpendicular to the rotation axis. For a slowly rotating cylinder of a radius $R$, we can use $\langle r^2 \rangle = R^2/2$ in Eq.~\eqref{eq_local_TE} to get the following approximation to the global temperature of the system:
\begin{align}
  {\overline T}^{\mathrm{TE}}(\Omega R) = T_0 \left(1 + \frac{\Omega^2R^2}{4}\right) + \dots \,.
  \label{eq_TE_global}
\end{align}
Thus, the TE picture suggests that rotation heats the medium: the higher the angular frequency $\Omega$, the higher global temperature. Therefore, in the presence of rotation, one needs weaker thermal background fluctuations to drive the system to a high-temperature phase, implying that the critical temperature must decrease with the rotation. This qualitatively and apparently intuitive result has also been obtained in the most analytical models applied to rotating (quark-)gluon plasma starting from Refs.~\cite{Chen:2015hfc, Jiang:2016wvv, Chernodub:2016kxh}. Surprisingly, the first-principle lattice simulations point out exactly the opposite picture: the global critical temperature of the thermal transition increases with the increase of the angular velocity~\cite{Braguta:2020biu, Braguta:2021jgn, Braguta:2022str, Yang:2023vsw, Yang:2026bzt}, thus challenging our intuition based on the Tolman-Ehrenfest law.

\vskip 1mm

{\bf Puzzle 2.} 
The TE picture~\eqref{eq_local_TE} implies that the medium should get hotter as we increase the distance from the rotation axis. Applied to a rotating plasma, the TE picture suggests that rotation produces a new, inhomogeneous phase with the confinement (hadron) region located closer to the axis of rotation and the deconfinement (quark-gluon plasma) region occupying outer layers~\cite{Chernodub:2020qah, Morales-Tejera:2025qvh}. The numerical first-principle results point out exactly the inverse order of the phases~\cite{Braguta:2023iyx, Braguta:2024zpi}: in a rotating gluon plasma, the deconfinement region appears in the core surrounded by the confinement phase. 

\vskip 1mm

{\bf Puzzle 3.} 
One could naturally expect that the moment of inertia of any object, including quark-gluon plasma~\cite{Chernodub:2016kxh, Singha:2025zvh, Gecic:2026iry}, is a positive quantity. On the contrary, the numerical simulations of SU(3) Yang-Mills theory show that the moment of inertia of gluon plasma takes negative values above the deconfinement transition temperature $T_c$ up to the ``supervortical'' temperature $T_s \simeq 1.5 T_c$~\cite{Braguta:2023yjn}. The same result, with a slightly different value of the supervortical temperature, has also been found in the recent  simulations of lattice QCD with dynamical quarks~\cite{Yang:2026bzt}. 

Numerical simulations indicate that the development of the negative moment of inertia is related to the thermal melting of the chromomagnetic gluon condensate~\cite{Braguta:2023tqz}. The microscopic mechanism behind this phenomenon can be explained by the negative Barnett effect, as proposed in Ref.~\cite{Braguta:2023tqz}. These ideas have been further developed in an analytical holographic setting~\cite{Li:2026pkd}. The negative moment of inertia of the quark-gluon plasma leads to the intriguing possibility that this state of matter may possess a time-crystalline thermodynamic ground state~\cite{Chernodub:2026rnt}.

\vskip 1mm

In our work, we show that all these puzzles are related to each other. In Section~\ref{sec_thermodynamics}, we demonstrate that the rise of the critical temperature with the increase in rotational frequency and the appearance of the inverted spatial structure of the inhomogeneous phase can be explained by the negative value of the moment of inertia. We derive a formula, valid for a first-order phase transition, that predicts the spatial position of the boundary between different phase regions of the inhomogeneous phase and also specifies the spatial arrangement of the phases. We further argue that the same quantity determines the quadratic curvature coefficient (``vortical curvature'') associated with the rise of the critical temperature with the angular velocity. We also comment on a difference between our prediction and a similar relation that has been obtained in Ref.~\cite{Wang:2025mmv}.

In Section~\ref{sec_lattice_results}, we support our findings with a first-principle simulation in lattice SU(3) Yang-Mills theory that confirms the proposed formula with a very good numerical accuracy. In Section~\ref{sec_centrifugal}, we argue that the spatial structure and negative moment of inertia found in lattice simulations point to an effective inward (negative) centrifugal force acting on quarks and gluons in the rotating plasma in the phenomenologically relevant temperature range $T_c < T < T_s \simeq 1.5\,T_c$. Our conclusions are given in the last Section. The Appendices provide analytical expressions for the vortical curvature in the case of a thermodynamic crossover and a second-order phase transition.

\section{Inhomogeneous thermodynamics}
\label{sec_thermodynamics}

\subsection{Phase boundary in the mixed phase}

Let us consider a thermodynamic system rotating about a fixed axis ${\bf e}_z$ with a time-independent angular velocity ${\boldsymbol{\Omega}} = \Omega\,{\bf e}_z$. Irrespective of the microscopic nature of the system, global thermal equilibrium requires rigid-body rotation, characterized by a spatially uniform and temporally constant angular velocity $\Omega$. In other words, the system undergoes stationary rotation without differential motion between its layers that otherwise would lead to entropy production that is inconsistent with the very notion of thermal equilibrium. 

We assume that the angular frequency $\Omega$ is controlled externally. Due to the rigid character of rotation, the linear velocity ${\boldsymbol{v}} = \boldsymbol{\Omega} \times \boldsymbol{r}$ of the volume element at the distance $r$ from the axis of rotation should not exceed the speed of light. Therefore, we require $|\Omega R| < 1$ to respect causality at the boundary of the system, $r = R$. In addition, we restrict our consideration to systems at vanishing charge densities, noting that finite densities can readily be incorporated by introducing the corresponding chemical potentials.

Rigidly rotating systems experience radial centrifugal forces and, therefore, are not homogeneous. This property is a natural consequence of the Tolman-Ehrenfest law that implies that heat has weight, which, in the a rotating system, is subjected to the centrifugal forces~\cite{Tolman:1930zza, Tolman:1930ona}. Therefore, a rotating body should possess an inhomogeneous temperature distribution in the global thermal equilibrium. In other words, the local temperature of a rotating physical body is a function of the radial distance~$r$ from the rotating axis, $T = T(r)$. In the thermodynamic relations used in this article, the temperature
\begin{align}
    {\mathsf T} = T(r = 0)\,,
    \label{eq_T_axis}
\end{align}
refers to the temperature of the system at the axis of rotation at $r = 0$.

To make our generic description closer to the physics of QCD, we assume that in the absence of rotation, the phase diagram of the theory has a two-phase structure, with the low-temperature phase at $T < T_{c0}$ corresponding to the confinement (hadronic) phase and the high-temperature phase at $T > T_{c0}$ being the deconfinement (quark-gluon plasma) phase. We consider both QCD, where the phases are separated by a smooth crossover~\cite{Aoki2006} and Yang-Mills theory, in which the finite-temperature transition between the confinement and deconfinement phases is a weak first-order phase transition~\cite{Brown1988}. The (critical) temperature of the transition between the phases in the non-rotating ($\Omega = 0$) system is denoted as $T_{c0}$. 

To be consistent with the symmetry of rotation, we consider the system in a cylindrical volume of the radius $R$ and the height $L_z$. It is convenient to write the free energy as an integral over the volume of the system:
\begin{align}
	F({\mathsf T}, \Omega, R) = 2 \pi L_z \int_0^R r d r \, f\bigl(T_{\rm loc}(r,\Omega), \Omega; r\bigr)\,, 
    \label{eq_F_formal}
\end{align}
where $f = f(T, \Omega; r)$ is the local free energy density, which obviously depends on the radial position $r$ of the volume element and on the angular velocity $\Omega$. The free energy density also depends on the local temperature $T_{\rm loc} = T_{\rm loc}(r,\Omega)$ at the radius $r$, which is related to the temperature $\mathsf T$ at the axis of rotation via Eq.~\eqref{eq_T_axis}. 

In Eq.~\eqref{eq_F_formal} we used the property that in global thermal equilibrium, the inhomogeneities appear only in the radial direction. This assertion is clarified by the first-principle lattice simulations in SU(3) Yang-Mills theory~\cite{Braguta:2023iyx, Braguta:2024zpi} and in QCD~\cite{Braguta:2026ofc, Yang:2026bzt}. The radial integrand in Eq.~\eqref{eq_F_formal} is bounded by the radius of the system, $r = R$.

Let us now consider the regime of slow rotation, $\Omega R {\ll} 1$, and assume that the system remains in the same thermodynamic phase throughout the whole cylindrical volume. Then, we can expand the free energy density in powers of the angular frequency~$\Omega$:
\begin{align}
	f(T, \Omega; r) = f_0(T) - \frac{f_2'(T)}{2} (\Omega r)^2 + O(\Omega^4)\,,
    \label{eq_f_series_0}
\end{align}
where $f_2'$ is a coefficient in the slow-velocity series. The higher-order $\Omega^4$ corrections are not shown. We assume that the system is invariant under the time reversal transformation, $t \to -t$ (for example, the background magnetic field is absent), so that the free energy density~\eqref{eq_f_series} is an even function of the angular frequency that flips, $\Omega \to - \Omega$. The appearance of the angular frequency $\Omega$ in the form of the particular combination $\Omega r$ in the second term in Eq.~\eqref{eq_f_series_0} will be discussed below.

In writing Eq.~\eqref{eq_f_series_0}, we neglect boundary effects at the edge of the rotating cylinder, $r = R$. The angular frequency $\Omega$ enters the series~\eqref{eq_f_series} only in terms of the product $\Omega r$, which is supported by thermodynamic arguments as well as by first-principle lattice simulations~\cite{Braguta:2024zpi, Yang:2026bzt}. 

The free energy density~\eqref{eq_f_series_0} enters the full free energy~\eqref{eq_F_formal} with the local temperature $T_{\rm loc} = T_{\rm loc}(r,\Omega)$. In the slowly rotating ensemble, the latter can be expanded over powers of $\Omega r$:
\begin{align}
	T_{\rm loc}(r, \Omega) = {\mathsf T} \bigl(1 + c (\Omega r)^2 \bigr) + O(\Omega^4)\,,
    \label{eq_T_r_Omega}
\end{align}
where $c$ is a dimensionless coefficient and the limiting value~\eqref{eq_T_axis} is satisfied. Substituting $T_{\rm loc} = T_{\rm loc}(r, \Omega)$ from Eq.~\eqref{eq_T_r_Omega} to Eq.~\eqref{eq_f_series_0} and expanding to the second power in the angular frequencies $\Omega$, one gets for the free energy density the following expression:
\begin{align}
    f(r,\Omega) \equiv &\, f(T_{\rm loc}(r,\Omega), \Omega; r) \nonumber \\
    = &\, f_0({\mathsf T}) - \frac{f_2({\mathsf T})}{2} (\Omega r)^2 + O\bigl((r\Omega)^4\bigr)\,,
    \label{eq_f_series}
\end{align}
where ${f}_2({\mathsf T}) = {f}'_2({\mathsf T}) + c {\mathsf T} s_0({\mathsf T}) $ and 
\begin{align}
	s_0 = - \frac{\partial f_0({\mathsf T})}{\partial {\mathsf T}} 
    \equiv 
    - \lim_{V \to \infty} \frac{1}{V}
    {\left(\frac{\partial F({\mathsf T}, \Omega)}{\partial {\mathsf T}} \right)}_{\rm \Omega = 0}\,,
\end{align}
is the entropy density of the nonrotating system. We used here the thermodynamic relation,
\begin{align}
	f_0(T + \delta T) = f_0(T) - s_0 \delta T + O\bigl((\delta T)^2\bigr)\,,
    \label{eq_f0_entropy}
\end{align}
for a local temperature variation, $T \to T + \delta T$. Equation~\eqref{eq_f_series} relates the local energy density at the radial point $r$ with the on-axis temperature $\mathsf T$.

Equation~\eqref{eq_T_r_Omega} has a clear physical interpretation: it describes the radial profile of the local kinetic temperature in the rotating system. While the Tolman–Ehrenfest law fixes the coefficient $c = 1/2$, its precise value is irrelevant to our subsequent analysis of rotational properties. The derivation connecting Eqs.~\eqref{eq_f_series_0} and \eqref{eq_f_series} is nevertheless presented for completeness.

Substituting the free-energy density~\eqref{eq_f_series} into Eq.~\eqref{eq_F_formal} we arrive at:\footnote{In our paper, we assume that the body rotates about one of its principal axes of inertia. Otherwise, the moment of inertia in Eq.~\eqref{eq_F_I} would take a form of a tensor~\cite{LL1}.}
\begin{align}
	F({\mathsf T},\Omega,R) = F_0({\mathsf T},R) - \frac{I({\mathsf T},R)}{2} \Omega^2 + O(\Omega^4)\,,
    \label{eq_F_I}
\end{align}
where $F_0 = V f_0$ is the energy density of the nonrotating system in the whole volume of the cylinder $V = \pi R^2 L_z$. The second term depends on the static moment of inertia $I({\mathsf T},R)$ of the system. It is convenient also to define the specific static moment of inertia~${\mathsf i}_2$~\cite{Braguta:2023tqz},
\begin{equation}
	{\mathsf i}_2({\mathsf T}) = \frac{I({\mathsf T},R)}{V R^2}\,,
    \label{eq_i_2_definition}
\end{equation}
which, for a body of a generic shape, takes the following form:
\begin{align}
	{\mathsf i}_2({\mathsf T}) = \alpha f_2(\mathsf{T})\,,\qquad \alpha = \frac{1}{VR^2}\int_V d^3 x \, r^2\,.
    \label{eq_I_i_2}
\end{align}
For a cylindrical geometry, $\alpha = 1/2$. Thus, the coefficient $f_2 = {\mathsf i}_2/\alpha$ in the free energy series representation~\eqref{eq_f_series} is nothing but the specific moment of inertia, up to the geometrical factor $\alpha$. 

In our discussions below, we continue to work with the cylindrical geometry, keeping $\alpha = 1/2$ as adopted in the calculations in analytical models. Then, we will restore the geometrical factor $\alpha$ and proceed to the lattice calculations, in which the spatial volume occupied by the system has, in general, a parallelepiped shape. For a cylinder, the series~\eqref{eq_f_series} read
\begin{equation}
    f({\mathsf T}, r,\Omega) = f_0({\mathsf T}) - \mathsf{i}_2({\mathsf T}) (\Omega r)^2 + O\bigl((r\Omega)^4\bigr)\,.
     \label{eq_f_series_i2}
\end{equation} 
The additional $R^2$ factor in the normalization~\eqref{eq_I_i_2} is chosen in order for the specific moment of inertia ${\mathsf i}_2$ to stay constant in the limit of large radius, $R$, as in the large volume (large $R$) limit, the moment of inertia behaves as a super-extensive quantity, $I \propto R^4$, which, together with the scaling $V \propto R^2$, implies ${\mathsf i}_2 \propto R^0$. Notice that the appearance of the angular velocity $\Omega$ in the combination $(\Omega r)^2$ in the second term of the free-energy density~\eqref{eq_f_series_0} ensures the correct scaling of the moment of inertia with the cylinder radius.

Also, it is important to notice that the quantity~\eqref{eq_I_i_2} has a sense of a static limit, $\Omega \to 0$, of the moment of inertia. Indeed, as the system rotates, it gets deformed by the centrifugal forces, and its moment of inertia changes with the angular frequency $\Omega$. These deformations affect the higher, $\Omega^4$ terms, that are not shown in the series~\eqref{eq_F_I}. We neglect these deformations in our work. 

To clarify the mechanical meaning of the second term in the free energy~\eqref{eq_F_I}, we remind that the appropriate thermodynamic potential of the rotating system is the free energy defined in the rotating reference frame,
\begin{align}
F({\mathsf T},\Omega) = E - {\mathsf T} S - \Omega J,
\label{eq_rot_free_energy}
\end{align}
where $E$, $S$, and $J$ are the energy, entropy, and angular momentum of the system, respectively. The control thermodynamic parameters in the corotating reference frame are the on-axis temperature ${\mathsf T}$ and the angular frequency~$\Omega$.

The differential of the free energy~\eqref{eq_rot_free_energy} is:
\begin{align}
d F = - S d{\mathsf T} - J d\Omega,
\label{eq_dF_rot}
\end{align}
where other thermodynamic variables, such as the volume and particle number, are assumed to be fixed. Consequently, one gets the angular momentum~\cite{LL5},
\begin{align}
J = -\left( \frac{\partial F}{\partial\Omega} \right)_{{\mathsf T}}\,,
\label{eq_J_from_F}
\end{align}
and the moment of inertia,
\begin{align}
I = -\left( \frac{\partial^2 F}{\partial\Omega^2} \right)_{{\mathsf T}}\,.
\label{eq_I_from_F}
\end{align}
Therefore, the second term in the free energy~\eqref{eq_F_I} corresponds to the rotational response with the moment of inertia~\eqref{eq_I_from_F} in the limit $\Omega \to 0$.

Now, let us discuss the phase transition in the system. As we mentioned earlier, a non-rotating system possesses a two-phase diagram that has a transition at certain temperature $T = T_{c0} \equiv T_c(\Omega = 0)$ that separates the low-temperature phase and the high-temperature phase. Since the non-rotating system is isotropic and homogeneous, the phase transition happens in the whole volume at the same temperature $T = T_{c0}$.

In a rotating medium, the ground state is not homogeneous in the radial direction, with the local temperature varying with the radial coordinate $r$. Therefore, one can reasonably suggest that as the on-axis temperature ${\mathsf T}$ approaches the critical temperature ${\mathsf T} = {\mathsf T}_c(r_{{\rm s}},\Omega)$, the system would develop a cylindrical interface as certain radius $r = r_{\rm s}$, that separates one phase at $r < r_{\rm s}$ with another phase at $r > r_{\rm s}$. These arguments suggest the emergence of a spatially inhomogeneous mixed phase, whose existence in rotating gluonic matter has indeed been established by lattice Yang–Mills simulations~\cite{Braguta:2023iyx, Braguta:2024zpi}. Motivated by the unconventional spatial arrangement of the coexisting phases revealed by these lattice simulations, we examine below the thermodynamics of the phase transition in a rotating system in detail.

For our purposes, it is convenient to define the on-axis temperature $\mathsf T$ for which the interface between the phases appears at the separation  radius $r = r_{\rm s}$ for a given angular frequency~$\Omega$:
\begin{align}
	{\mathsf T} = {\mathsf T}_c(r_{{\rm s}},\Omega)\,.
    \label{eq_T_rc_Omega}
\end{align}
For slow frequencies with $\Omega r_{\rm s} \ll 1$, we expect a quadratic behavior of the critical on-axis temperature that determines the radius of the interface $r_{\rm s}$ of the confinement-deconfinement regions:
\begin{align}
	{\mathsf T}_c(r_{{\rm s}},\Omega) = T_{c0} \Bigl[ 1 + \kappa_2 (\Omega r_{\rm s})^2 + O\bigl((\Omega r_{\rm s})^4\bigr) \Bigr]\,,
    \label{eq_T_rc_Omega_slow}
\end{align} 
Here $\kappa_2$ is a dimensionless ``vortical curvature'' coefficient that we determine below. This equation naturally implies that at $\Omega = 0$, the phase transition occurs when the on-axis temperature reaches the critical temperature of the non-rotating plasma, ${\mathsf T}_c(r_{{\rm s}},\Omega = 0) = T_{c0}$. The $(\Omega r)^2$ behavior of the second term in Eq.~\eqref{eq_T_rc_Omega_slow} is consistent with the generic behavior of the local quantities such as free energy density~\eqref{eq_f_series_0}. In slowly rotating gluon plasma, Eq.~\eqref{eq_T_rc_Omega_slow} has been established with high accuracy in numerical lattice simulations of SU(3) Yang-Mills theory~\cite{Braguta:2024zpi}. 

Below we will derive the vortical curvature $\kappa_2$ based on thermodynamic relations. However, before proceeding further, let us discuss what the sign of this coefficient in Eq.~\eqref{eq_T_rc_Omega_slow} implies for the spatial structure of the mixed inhomogeneous phase. At a vanishing rotation, $\Omega = 0$, the arrangement of phases is clear: if the on-axis temperature exceeds the critical temperature in the absence of rotation, ${\mathsf T} > T_{c0}$, then the full system appears in the deconfinement (quark-gluon plasma) phase, while if the on-axis temperature is lower, ${\mathsf T} < T_{c0}$, then the matter appears in the confinement (hadronic) phase. 

We now consider a rotating system, $\Omega \neq 0$, in which the matter can form an inhomogeneous phase with two coexisting phase regions separated by a cylindrical interface of radius $r_{\rm s}$.
Notice that at small angular velocity, rotational effects remain negligible in the immediate vicinity of the rotation axis. In other words, the properties of rotating gluodynamics in this region remain the same as in non-rotating one~\cite{Braguta:2023iyx, Braguta:2024zpi}.
Therefore, for a positive vortical curvature $\kappa_2 > 0$, the on-axis temperature exceeds the critical temperature by $\delta {\mathsf T} = \kappa_2 (\Omega r_{\rm s})^2 > 0$, implying that the vicinity of the rotation axis is occupied by the deconfined (QGP) phase. The resulting spatial phase structure consists of a deconfined core ($r < r_{\rm s}$) surrounded by a confined outer shell ($r > r_{\rm s}$). This spatial ordering of phases disagrees with a naive argument based on the Tolman-Ehrenfest picture~\eqref{eq_local_TE} in which rotation is assumed to heat the circulating medium.

If the vortical curvature in Eq.~\eqref{eq_T_rc_Omega_slow} is negative, $\kappa_2 < 0$, then  the on-axis temperature is  below the critical temperature by $\delta {\mathsf T} = \kappa_2 (\Omega r_{\rm s})^2 < 0$, thus bringing the central region to the confinement (hadronic) domain at $r < r_{\rm s}$. The outer layer is taken then by the deconfinement (QGP) phase. This arrangement of phases agrees with the Tolman-Ehrenfest picture. The lattice simulations show that $\kappa_2 > 0$, thus implying that the kinetic local TE temperature is not the only factor that affects the spatial arrangement of phases~\cite{Braguta:2024zpi}. We summarize these considerations in Table~\ref{tbl_arrangement_phases}. 

\begin{table}[!htb]
    \centering
\renewcommand{\arraystretch}{1.3}
\begin{tabular}{c|c|c|c|c}
\arrayrulecolor{gray}
\hline
\hline
\multirow{2}{*}{sign of $\kappa_2$} &  \multicolumn{2}{c|}{arrangement of phases} & \multirow{2}{*}{TE} & \multirow{2}{*}{found} \\
\cline{2-3}
               & interior ($r < r_{\rm s}$) & exterior ($r > r_{\rm s}$) & & \\
\hline
$\kappa_2 > 0$ & deconfinement & confinement & \textcolor{red!65!black}{\ding{55}} & \textcolor{green!65!black}{$\checkmark$} \\
\hline
$\kappa_2 < 0$ & confinement & deconfinement & \textcolor{green!65!black}{$\checkmark$} & \textcolor{red!65!black}{\ding{55}} \\
\hline
\hline
\end{tabular}
    \caption{The spatial arrangement of phases of the confining and deconfining regions in the inhomogeneous phase of rotating plasma for positive and negative $\kappa_2$ that encodes the response of the critical on-axis temperature~\eqref{eq_T_rc_Omega_slow} to slow rotation. The correspondence of the arrangement of the regions with the expectations of the Tolman-Ehrenfest law is shown in the third column. The $\kappa_2 > 0$ result, found numerically in lattice simulations~\cite{Braguta:2023iyx, Braguta:2024zpi}, is marked by the check mark at the last column.}
    \label{tbl_arrangement_phases}
\end{table}

The free energy~\eqref{eq_F_formal} has three contributions,
\begin{align}
	F = F^{({\rm int})} + F^{({\rm ext})} +  F^{({\rm srf})}
    \,, 
    \label{eq_F_rs_sum}
\end{align}
coming from the free energy of the phases at the interior and exterior, and the interface between them, 
respectively:
\begin{subequations}
\begin{align}
	F^{({\rm int})} = &\,  2 \pi L_z \int_0^{r_{\rm s}} r d r \, f^{({\rm int})}(T_{\rm loc}(r,\Omega), \Omega; r)\,,\\
	F^{({\rm ext})} = &\, 2 \pi L_z \int_{r_{\rm s}}^R r d r \, f^{({\rm ext})}(T_{\rm loc}(r,\Omega), \Omega; r) \,, \\
    F^{({\rm srf})} = &\, 2 \pi L_z r_{\rm s} \sigma \,.
\end{align}
\label{eq_F_components}
\end{subequations}
The surface term is given in the thin-interface approximation. 

In the expressions for the free energy~\eqref{eq_F_rs_sum} and \eqref{eq_F_components}, the radius of the interface separating the two phases, $r_{\rm s}$, enters as a variational parameter whose equilibrium value is determined by the minimization of the free energy:
\begin{align}
	\frac{\partial F}{\partial r_{\rm s}} = 0\,.
    \label{eq_f_equilibrium_dFdr}
\end{align}
Equations~\eqref{eq_F_rs_sum}, \eqref{eq_F_components} and \eqref{eq_f_equilibrium_dFdr} give us the simple equilibrium condition
\begin{align}
	p^{({\rm int})}(r_{\rm s},\Omega) - p^{({\rm ext})}(r_{\rm s},\Omega)  + \frac{\sigma}{r_{\rm s}} = 0\,,
    \label{eq_Young_Laplace}
\end{align}
where the first line represents the difference in the pressures in the interior ($\alpha = {\rm int}$) and the exterior ($\alpha = {\rm ext}$),
\begin{align}
	p^{(\alpha)}(r_{\rm s},\Omega) = - f^{(\alpha)}\bigl(T_{\rm loc}(r_{\rm s},\Omega), \Omega; r_{\rm s}\bigr)\,, 
    \label{eq_p_alpha}
\end{align}
while the last term in Eq.~\eqref{eq_Young_Laplace} gives us the additional pressure of the surface interface between the phases. These contributions should equilibrate each other along the interface between the phases at $r = r_{\rm s}$. Equation~\eqref{eq_Young_Laplace} is the Young–Laplace equation~\cite{LL6} for a stationary cylindrical interface with a temperature-independent surface tension $\sigma$.

For a vanishing rotation frequency, $\Omega \to 0$, the system approaches the homogeneous phase with the interface between the phases pushed to infinity, $r_{\rm s} \to \infty$. Thus, we expect that for slow enough rotation, $\Omega r_{\rm s} \ll 1$, the interface terms make a negligible contribution, as the last term in the equilibrium equation~\eqref{eq_Young_Laplace} can be omitted. We get the equilibrium condition:
\begin{align}
	p^{({\rm int})}(r_{\rm s},\Omega) - p^{({\rm ext})}(r_{\rm s},\Omega) = 0\,, \qquad [\Omega r_{\rm s} \ll 1]\,,
    \label{eq_equilibrium_p}
\end{align}
which implies that the pressures acting on the inner and the outer sides of the interface should coincide. 

Using the local series of the free energy density~\eqref{eq_f_series} and the identification with the local pressure~\eqref{eq_p_alpha}, and neglecting the subleading $\Omega^4$ corrections, we get for the equilibrium condition~\eqref{eq_equilibrium_p} the following relation:
\begin{align}
	f^{({\rm int})}_0({\mathsf T}) - f^{({\rm ext})}_0({\mathsf T}) 
    = \Bigl[{\mathsf i}^{({\rm int})}_2({\mathsf T}) - {\mathsf i}^{({\rm ext})}_2({\mathsf T}) \Bigr](\Omega r_s)^2\,.
    \label{eq_f_equilibrium_0}
\end{align}
This equation sets the condition on the on-axis temperature $\mathsf T$, Eq.~\eqref{eq_T_rc_Omega}, such that at the angular frequency $\Omega$, the transition interface appears at the radial distance $r_{\rm s}$. 

We then use the first $\Omega^2$ correction to the on-axis temperature~\eqref{eq_T_rc_Omega_slow} and solve the equilibrium condition~\eqref{eq_f_equilibrium_0} in the order $\Omega^2$. At the left-hand side of the above equation, the variation of the free energy densities $f^{(\alpha)}_0({\mathsf T})$ due to the shift of the on-axis temperature $\mathsf T$ can be expressed via the entropy density~\eqref{eq_f0_entropy}. The same $\Omega^2$-variation of the specific moments of inertia, ${\mathsf i}^{(\alpha)}_2({\mathsf T})$, leads to the 
$\Omega^4$ correction in the right-hand side of the same equation~\eqref{eq_f_equilibrium_0}, and thus can be neglected. Then, Eq.~\eqref{eq_f_equilibrium_0} reduces to:
\begin{align}
	 f^{({\rm int})}_0(T_{c0}) - &\, f^{({\rm ext})}_0(T_{c0}) \nonumber\\
    - &\, 
    \Bigl[s_0^{({\rm int})}(T_{c0}) - s_0^{({\rm ext})}(T_{c0}) \Bigr] T_{c0} \kappa_2 (\Omega r_s)^2 \nonumber \\
    = &\, \Bigl[{\mathsf i}^{({\rm int})}_2(T_{c0}) - {\mathsf i}^{({\rm ext})}_2(T_{c0}) \Bigr](\Omega r_s)^2\,.
    \label{eq_f_equilibrium_1}
\end{align}
In a non-rotating system in thermal equilibrium, the transition between the phases is determined by the condition $f^{({\rm int})}_0(T_{c0}) = f^{({\rm ext})}_0(T_{c0})$, implying that the first line in the above relation~\eqref{eq_f_equilibrium_1} vanishes. One gets, therefore:
\begin{align}
    \kappa_2 
    = - \frac{{\mathsf i}^{({\rm int})}_2(T_{c0}) - {\mathsf i}^{({\rm ext})}_2(T_{c0})}{s_0^{({\rm int})}(T_{c0}) - s_0^{({\rm ext})}(T_{c0})} \cdot \frac{1}{T_{c0}}\,.
    \label{eq_f_equilibrium_3}
\end{align}
The numerator contains the discontinuity of the specific moment of inertia~\eqref{eq_I_i_2} at the first-order phase transition, while the numerator depends on the discontinuity of the specific entropy~\eqref{eq_f0_entropy}.

According to Table~\ref{tbl_arrangement_phases}, the sign of this coefficient determines the spatial ordering of the regions in the inhomogeneous phase of rotating strongly interacting matter. Despite the fact that we have not specified the nature of the internal (``int'') and external (``ext'') regions that enter explicitly the curvature coefficient~\eqref{eq_f_equilibrium_3}, the assignment of the particular phases to these regions  (either confinement or deconfinement to ``int'' and, correspondingly, deconfinement or confinement to ``ext'') does not affect the value of $\kappa_2$ because Eq.~\eqref{eq_f_equilibrium_3} is invariant under the permutation ``int''$\leftrightarrow$``ext''. 

It is worth noting that lattice studies of rotating gluodynamics \cite{Braguta:2023iyx, Braguta:2024zpi} were performed at an imaginary angular velocity $\Omega_I = - i \Omega$, followed by analytical continuation to a real $\Omega$. Under imaginary rotation, the spatial distribution of phases is inverted compared to real rotation, with confinement occurring in the central region and deconfinement in the outer (peripheral) regions. Applying the method presented above to the case of imaginary rotation yields the same expression for the $\kappa_2$ (\ref{eq_f_equilibrium_3}) coefficient, simply replacing $\Omega^2 \to \Omega_I^2$ in Eq.~(\ref{eq_T_rc_Omega_slow}).

The $\kappa_2$ coefficient~\eqref{eq_f_equilibrium_3} is expressed via the ratio of two discontinuities of two quantities at the first-order phase transition. The numerator is the discontinuity of the specific moment of inertia,
\begin{align}
	\Delta {\mathsf i}_2 = {\mathsf i}^{({\rm deconf})}_2(T_{c0}) - {\mathsf i}^{({\rm conf})}_2(T_{c0})\,,
    \label{eq_Delta_kappa_2}
\end{align}
while the denominator is expressed via the discontinuity in the entropy density,
\begin{align}
	\Delta s_0 = s^{({\rm deconf})}_0(T_{c0}) - s^{({\rm conf})}_0(T_{c0})\,.
    \label{eq_Delta_s_0} 
\end{align}
Thus, we arrive at the following expression for the $\kappa_2$ coefficient~\eqref{eq_f_equilibrium_3}:\footnote{This formula can be generalized for an object of an arbitrary geometric shape as shown in Eq.~\eqref{eq_kappa2_latt} below.}
\begin{align}
	\kappa_2 = - \frac{\Delta {\mathsf i}_2}{T_{c0} \Delta s_0}\,.
    \label{eq_kappa2_analytical}
\end{align}

The quadratic behavior of the transition temperature~\eqref{eq_T_rc_Omega_slow} with curvatures given by the ratio of the discontinuities of thermodynamic quantities at the first-order phase transition~\eqref{eq_kappa2_analytical} is similar to the behavior of the critical temperature in the presence of the $\theta$ parameter discussed in Refs.~\cite{DElia:2012pvq, DElia:2013uaf, Borsanyi:2022fub}. A somewhat similar method has been used in Ref.~\cite{Wang:2025mmv} to investigate the global bulk transition in rotating gluon matter (we discuss this question in the next subsection). 

The numerical data of Ref.~\cite{Braguta:2023kwl, Braguta:2023yjn} strongly suggest that the discontinuity of the moment of inertia is a negative quantity $\Delta {\mathsf i}_2 < 0$. The transition from confinement to deconfinement results to the increase of the absolute value of $\mathsf{i}_2$, but since it takes negative values close to the critical temperature, the difference~\eqref{eq_Delta_kappa_2} is negative.  The quantity ${\mathcal L}$ is the latent heat, which is an extensive quantity proportional to the volume of the system, $V$ and the latent heat density per unit volume, $\ell$:
\begin{align}
          {\mathcal L} \equiv \ell V = T_{c0} \Delta S_0,
          \quad
          \ell = T_{c0} \Delta s_0,
          \quad \Delta s_0 = V \Delta S_0,
          \label{eq_latent_heat} 
\end{align}
where, 
\begin{align}
S_0 = -\left( \frac{\partial F}{\partial T} \right)_{\Omega = 0}\,,
\label{eq_S_from_F}
\end{align} 
is the entropy of the system at a vanishing angular velocity, $\Omega = 0$. In Eq.~\eqref{eq_latent_heat}, $\Delta S_0$ is the difference in the entropies of the system at the deconfinement and confinement sides of the first-order phase transition. 

\begin{figure}[!htb]
    \centering
    \includegraphics[width=0.85\linewidth]{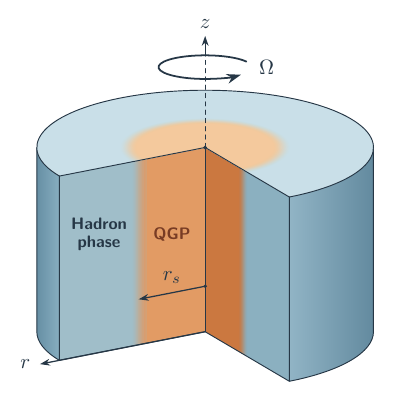}
    \caption{Illustration of the spatial arrangement of the confining and deconfining phases in the inhomogeneous state of gluon plasma observed in lattice simulations~\cite{Braguta:2023iyx, Braguta:2024zpi}. The deconfined (quark–gluon plasma, in QCD) phase occupies the central region around the rotation axis, while the confined (hadronic) phase extends toward the periphery of the rotating system at finite temperature. The radial position $r_{\rm s} = r_{\rm s}({\mathsf T},\Omega)$ of the phase boundary is an increasing function of the on-axis temperature ${\mathsf T}$ and a decreasing function of the angular velocity $\Omega$.}
    \label{fig_two_phases_illustration}
\end{figure}

Thermodynamics implies that for an equilibrium first-order phase transition driven by increasing temperature, the latent heat is a positive quantity~\cite{LL5}. Therefore, thermodynamically, $\Delta s_0 > 0$. Thus, we arrive at the conclusion that the curvature~\eqref{eq_kappa2_analytical} of the critical on-axis temperature that determines the radius of the interface $r_{\rm s}$ of the confinement-deconfinement regions~\eqref{eq_T_rc_Omega_slow} is a positive quantity, $\kappa_2>0$. According to Table~\ref{tbl_arrangement_phases}, our result indicates that the arrangement of phases corresponds to the decofinement (QGP) phase located in the inner region close to the rotation axis, while the confinement phase occupied the rest of space. While this conclusion contradicts the naive Tolman-Ehrenfest picture of a rotating medium, it agrees with the results of lattice simulations~\cite{Braguta:2023iyx, Braguta:2024zpi}. The phase arrangement is schematically illustrated in Fig.~\ref{fig_two_phases_illustration}.

Summarizing, our analytical analysis of this section allows us to connect two seemingly different and equally provocative first-principle observations made in lattice Yang-Mills theory: the negative moment of inertia of gluon matter at one side~\cite{Braguta:2023yjn, Braguta:2023tqz} and the unexpected arrangement of phases in the same rotating gluon matter at the other side~\cite{Braguta:2023iyx, Braguta:2024zpi}.

To make our analysis quantitative, in the next section we analyze the discontinuity of the moment of inertia~\eqref{eq_Delta_kappa_2} at the first-order phase transition in SU(3) Yang-Mills theory. Then, using  numerical data for the latent heat and related discontinuity of the specific entropy~\eqref{eq_Delta_s_0}, we numerically evaluate the curvature coefficient~\eqref{eq_kappa2_analytical} and compare it with the previously published lattice data.

\subsection{Global phase transition}

\begin{figure}[tb]
    \centering
    \includegraphics[width=1\linewidth]{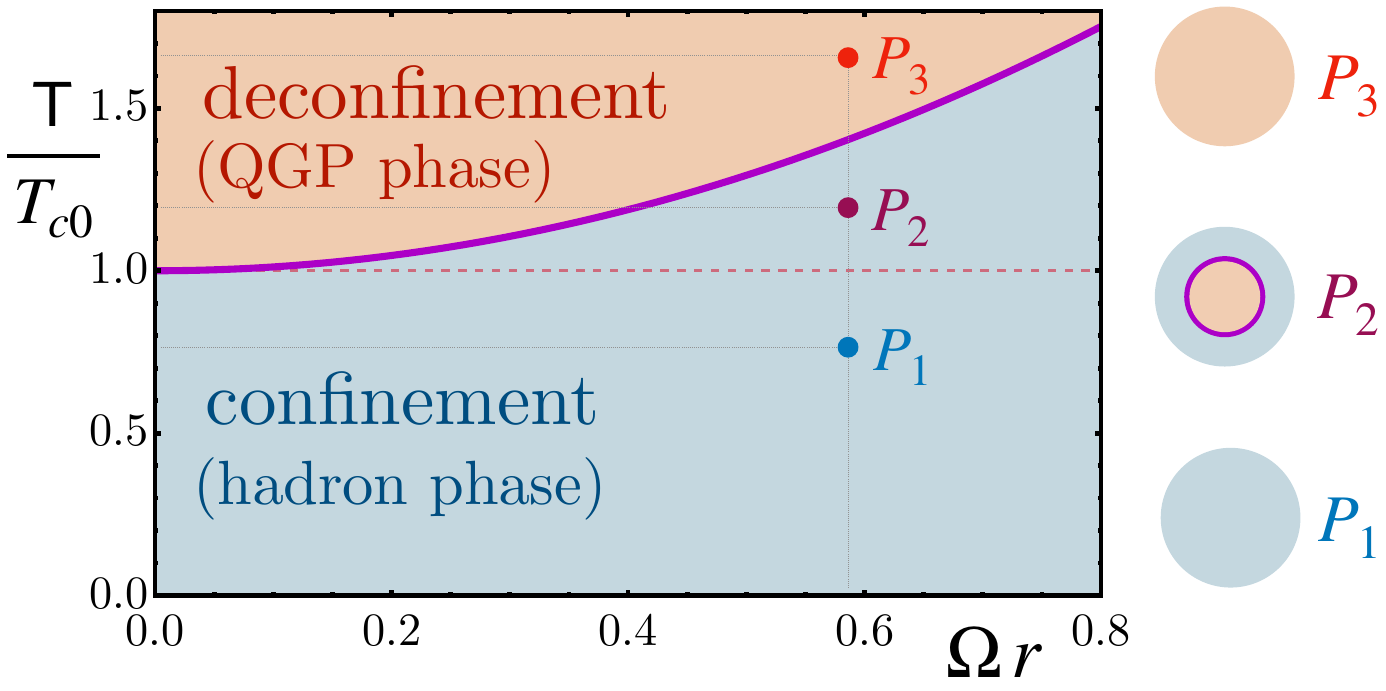}
    \caption{A schematic phase diagram of the spatial structure of the rotating (quark-)gluonic matter at a fixed angular velocity $\Omega$: The critical on-axis temperature $\mathsf T$ is shown as a function of the radial coordinate $r$. The bold solid magenta line indicates, for convenience, the transition between the confinement (hadron) phase and the deconfinement (QGP) phase. The phase structure is also summarized in Table~\ref{tbl_three_phases}. The three images on the right show the spatial structure of the phases in the representative points $P_1$, $P_2$ and $P_3$ in the plane normal to the rotating axis. The thin horizontal and vertical lines are shown for convenience to mark the positions of these points.}
    \label{fig_diagram_2d}
\end{figure}

Our analytical arguments given above, supported by the numerical observation of the negative moment of inertia in Ref.~\cite{Braguta:2023yjn, Braguta:2023tqz}, and also the numerical data of Refs.~\cite{Braguta:2023iyx, Braguta:2024zpi} imply that the phase diagram of rotating gluon plasma (and, likewise, quark-gluon plasma) has three phases, visualized in Fig.~\ref{fig_diagram_2d}: 
\begin{itemize}
    \item[(i)] Confinement (hadron) phase in the whole volume if the on-axis temperature ${\mathsf T}$ of the rotating  system is lower than the critical bulk temperature, ${\mathsf T} < T_{c0}$. (point $P_1$ in Fig.~\ref{fig_diagram_2d}).

    \item[(ii)] Mixed inhomogeneous phase in which the deconfinement region extends from the center of the rotation axis to the radius $r_{\rm s} = r_{\rm s}({\mathsf T}, \Omega)$ and the confinement region occupies the rest of space at $r > r_{\rm s}$. This inhomogeneous phase emerges when the on-axis temperature is higher than the critical bulk temperature, ${\mathsf T} > T_{c0}$, and the radius of the system is larger than the critical radius, $R > r_{\rm s}({\mathsf T}, \Omega)$ (point $P_2$ in Fig.~\ref{fig_diagram_2d}).

    \item[(iii)] Deconfinement (quark-gluon plasma) phase in the whole volume of the rotating system, if the on-axis temperature is higher than the critical bulk temperature, ${\mathsf T} > T_{c0}$, and if the radius of the system $r_{\rm s}$ is smaller than the critical radius, $r_{\rm s} < r_{\rm s}({\mathsf T}, \Omega)$ (point $P_3$ in Fig.~\ref{fig_diagram_2d}).

\end{itemize}
The phase structure is also summarized in Table~\ref{tbl_three_phases}.

\begin{table}[tb]
    \centering
\renewcommand{\arraystretch}{1.1}
    \begin{tabular}{c|c|c|c|c}
\hline
\hline
\multicolumn{2}{c|}{phase}   & on-axis      & radius of  & Example\\
\cline{1-2}
Yang-Mills     & QCD         &  temperature & the system & in Fig.~\ref{fig_diagram_2d}\\
\hline     
confinement    & hadron      & ${\mathsf T} < T_{c0}$    & any             & $P_1$\\
     mixed     & mixed       & ${\mathsf T} > T_{c0}$    & $R > r_{\rm s}$ & $P_2$ \\
deconfinement  & QGP         & ${\mathsf T} > T_{c0}$    & $R < r_{\rm s}$ & $P_3$ \\
\hline
\hline
    \end{tabular}
    \caption{The phase structure of rotating Yang-Mills theory (QCD) in a cylindrical volume of the radius $R$ at a fixed angular frequency~$\Omega$. The critical on-axis temperature ${\mathsf T} = {\mathsf T}_c$ for which the interface between the phases appears at the separation radius $r = r_{\rm s}$ is given in Eq.~\eqref{eq_T_rc_Omega} with the slow-rotation behavior presented by the series in Eq.~\eqref{eq_T_rc_Omega_slow}. The last column shows the example points in Fig.~\ref{fig_diagram_2d}.}
    \label{tbl_three_phases}
\end{table}

The existence of the inhomogeneous phase caused by rotation makes the ``bulk'' confinement-deconfinement (or, hadron phase-QGP) temperature not a well-defined physical quantity. The notion of a unique deconfinement temperature in a rotating system is ill-defined unless the system size is specified and the criterion for identifying the transition is explicitly established. This assertion can be illustrated by the following reasoning. 

Consider, for example, a cylinder of a fixed radius $R$ filled with high-temperature quark-gluon plasma that occupies the whole volume of the cylinder. Now, let us decrease the temperature. 

As the on-axis temperature $\mathsf T$ equalizes with the critical temperature ${\mathsf T}_{c2} = {\mathsf T}_c(R,\Omega)$, Eq.~\eqref{eq_T_rc_Omega}, the border of the plasma coincides with the radius of the system, $r_{\rm s} = R$. At this temperature, plasma still fills in the whole cylinder. 

As we decrease the on-axis temperature slightly further, plasma in the cylinder forms an inhomogeneous state: the deconfinement region is located close to the cylinder axis, while the confinement region occupies the rest of the volume. The mentioned critical temperature ${\mathsf T}_{c2}$ (marked by a solid magenta line in Fig.~\ref{fig_diagram_2d}) cannot, strictly speaking, be associated with a ``genuine'' confinement-deconfinement (or hadron-QGP) transition temperature because the deconfinement (QGP) region still exists below this temperature value, albeit in a part of the volume of the system. 

As the on-axis temperature decreases below the critical bulk temperature, ${\mathsf T} = {\mathsf T}_{c1} \equiv T_{c0}$ (marked by a horizontal dashed red line in Fig.~\ref{fig_diagram_2d}), the deconfinement (QGP) region disappears and the mixed phase ceases to exist. 

The transition temperature ${\mathsf T}_{c1}$ between the confinement phase and the mixed confinement-deconfinement phase does not depend on the angular velocity $\Omega$~\cite{Braguta:2024zpi} and, therefore, there is no reason to associate it with a rotation-induced transition temperature. On the other hand, the transition temperature ${\mathsf T}_{c2}$ between the mixed phase and the deconfinement phase does depend on the angular velocity $\Omega$ and, in the slow-rotation limit, has the already established parabolic behavior~\eqref{eq_T_rc_Omega_slow}. However, this critical temperature also depends on the radius of the cylinder $R$ because the central deconfining (QGP) region has an $\Omega$-dependent spatial boundary. 

Summarizing, we associate the rotational deconfinement temperature with the disappearance of the mixed phase and the onset of complete deconfinement across the whole system:\footnote{Our prediction for the curvature~\eqref{eq_kappa2_bulk_Omega_slow} of the transition~\eqref{eq_T_bulk_Omega_slow} differs by a numerical factor from a similar result of Ref.~\cite{Wang:2025mmv}. The reason for the difference is that our derivation explicitly takes into account the emergence of the inhomogeneous mixed phase, while the derivation of Ref.~\cite{Wang:2025mmv} is based on a Clapeyron–Clausius relation for the critical behavior in the whole volume~\cite{LL5}.}
\begin{align}
	&\, {\mathsf T}_c(\Omega, R) = T_{c0} \Bigl[ 1 + \kappa_2 (\Omega R)^2 + \dots \bigr) \Bigr]\,, 
\label{eq_T_bulk_Omega_slow}\\
&\, \kappa_2 = - \frac{\Delta {\mathsf i}_2}{T_{c0} \Delta s_0}\,, 
\quad
\Rightarrow
\quad
\kappa_2 = - \frac{\Delta I}{{\mathcal L} R^2}\,, 
    \label{eq_kappa2_bulk_Omega_slow}
\end{align}
where we used Eqs.~\eqref{eq_I_i_2}, \eqref{eq_T_rc_Omega_slow}, \eqref{eq_kappa2_analytical} and \eqref{eq_latent_heat} in a slowly rotating regime, $\Omega R \ll 1$. 

\section{Lattice determination of the vortical curvature of the transition}
\label{sec_lattice_results}
The free energy of a slowly rotating system of characteristic radius $R$ can be represented as a series~\eqref{eq_F_I} in the angular velocity~$\Omega$. It is directly related to the trace anomaly and the thermodynamic quantities such as the energy density $\epsilon$ and the pressure $p$ of the finite-temperature gluon matter. In lattice simulations, it is convenient to express the trace anomaly via the dimensionless ratio~\cite{Boyd:1996bx}:
\begin{equation}\label{eq_I_lattice}
    \frac{\epsilon - 3p}{T^4} = N_t^4 a \frac{d \beta}{d a} \bigl[ \langle  s_g \rangle\bigr]^\textrm{sub}\,,
\end{equation}
where $s_g = T/V \cdot S_g$ is a lattice action density. The right-hand side of this expression contains the renormalized quantity, $\left[ \langle O \rangle \right]^\textrm{sub} = \langle O \rangle_{T} - \langle O \rangle_{T=0} = \langle O \rangle_{N_t} - \langle O \rangle_{N_t \to {\infty}}$, that subtracts a zero-temperature contribution and cancels a perturbative $a^4$ divergence on a $N_t \times N_s^3$ lattice. The normalized free energy can be obtained by an integration of the trace anomaly~\cite{Boyd:1996bx}:
\begin{equation}
    \frac{F}{V T^4} = - \int_0^T \! \frac{dT'}{T'} \frac{(\epsilon - 3p)(T')}{T'^4}\,.
\end{equation}

The same lattice procedure can also be used to determine the static moment of inertia~\cite{Braguta:2023kwl, Braguta:2023tqz}:
\begin{equation}\label{eq_i2_lattice}
    \frac{\mathsf{i}_2}{T^4} = 
    - \frac{4 N_t^4}{N_s^2} \Big[ N_s^3 N_t \big(\langle  s_1^2 \rangle - \langle s_1 \rangle^2 \big) 
    + \langle 2 s_2 \rangle \Big]^\textrm{sub}\,,
\end{equation}
where $s_i = T/V \cdot S_i$ are the densities of the operators $S_i$ that appear in the Euclidean action of gluons rotating with imaginary angular velocity $\Omega_I$,
$S_G^{\Omega} = S_0 + \Omega_I S_1 + \Omega_I^2 S_2$, with $S_0 = \beta S_g$~\cite{Braguta:2023kwl, Braguta:2023tqz, Braguta:2023qex}.
Note that by convention, the quantity $s_g$ does not include the lattice coupling $\beta$, whereas the operators $s_i$ include it.

The phase transition in gluodynamics is of the first order, and the expectation values of the operators~\eqref{eq_I_lattice},~\eqref{eq_i2_lattice} changes discontinuously at the phase transition point in the thermodynamic limit. The discontinuity of trace anomaly, calculated in Refs.~\cite{Beinlich:1996xg, Lucini:2005vg, Shirogane:2016zbf, Shirogane:2020muc, Borsanyi:2022xml, Lucini:2023irm, Giusti:2025fxu} using several numerical methods, is related to the discontinuity of entropy~\eqref{eq_Delta_s_0} and, consequently, to the latent heat~\eqref{eq_latent_heat}:
\begin{align}
    \ell = \Delta(\epsilon-3p) \equiv T_c \Delta s_0\,.
    \label{eq_latent_anomaly}
\end{align}

\begin{figure}[!htb]
    \centering
    \includegraphics[width=0.99\linewidth]{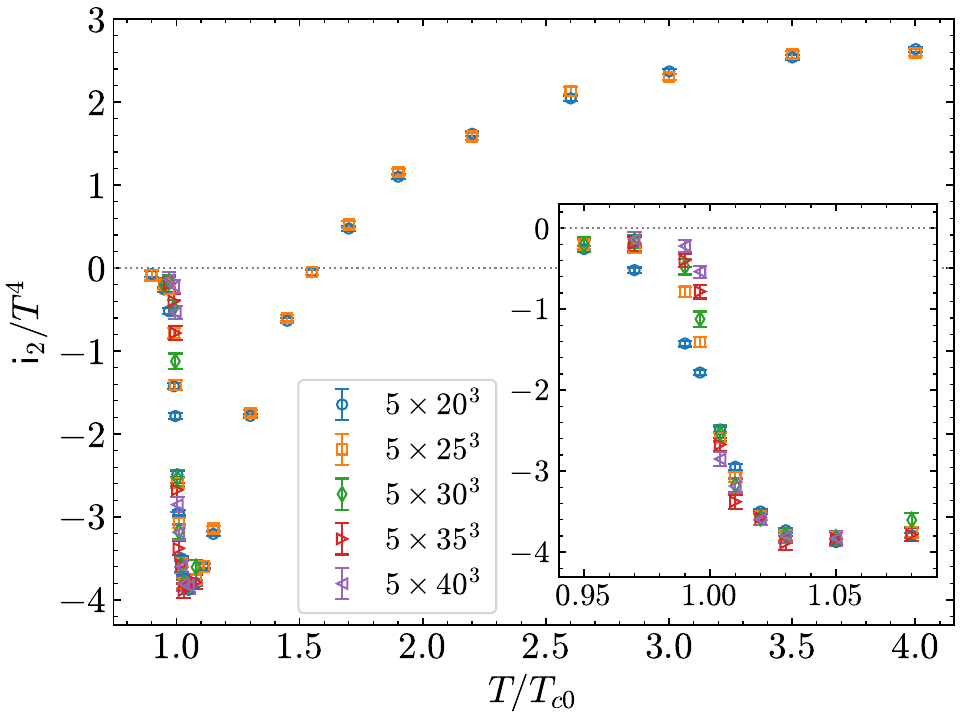}
    \caption{Dependence of the specific moment of inertia~\eqref{eq_i2_lattice} on the spatial volume of lattice $N_s^3$ at a fixed spatial size $N_t = 5$. The data from lattices $N_s\times N_s^3$ were used for zero-temperature subtraction.} 
    \label{fig:i2_volume}
\end{figure}

The specific moment of inertia demonstrates a similar sharp change at the critical temperature $T_{c0}$. The signatures of the discontinuity can already be seen from the finite-volume calculations, as the change in this quantity at the critical temperature becomes sharper as the spatial volume of the system increases, Fig.~\ref{fig:i2_volume}.

To calculate discontinuities of the operators~\eqref{eq_I_lattice} and \eqref{eq_i2_lattice} accurately, we implement a numerical technique of Ref.~\cite{Borsanyi:2022xml}.
We generate ensembles precisely at the critical lattice gauge coupling $\beta_c$ on the lattices of growing spatial sizes, $5\times N_s^3$, $N_s = 20, 25, 30, 35, 40$, using tree-level improved Symanzik lattice gauge action. The values of the critical coupling have been taken from Ref.~\cite{Borsanyi:2022xml}.

Note that calculating the discontinuity in the moment of inertia~\eqref{eq_i2_lattice} requires substantially higher statistics than computing the latent heat, since the $s_1$~contribution involves the square of a volume-integrated operator. At a fixed physical volume, the computational cost of achieving a given statistical precision is expected to scale as $N_t^{12}$, compared to $N_t^8$ for the latent heat. Given these computational limitations, we restrict our analysis to lattices with finite $N_t=5$, leaving the continuum extrapolation for future work.

The Polyakov loop histograms at the transition point have a two-peak structure, corresponding to the confinement and deconfinement phases~\cite{Borsanyi:2022xml}. We, therefore, split each ensemble into two sub-ensembles. The separation threshold is chosen as the position of the minimum between the two peaks of the Polyakov loop histogram. Then, the difference in the expectation values of an operator $\mathcal{O}$ calculated at each sub-ensemble, $\Delta \mathcal{O} = \langle \mathcal{O}\rangle_{\rm deconf} - \langle\mathcal{O}\rangle_{\rm conf}$ gives us the discontinuity of this observable between phases at the critical temperature. Note that the discontinuity $\Delta \mathcal{O}$ has no ultraviolet vacuum divergencies because they cancel in the difference between the expectation values at both sides of the transition. Therefore, the zero-temperature subtraction analogous to that in Eq.~\eqref{eq_i2_lattice} is unnecessary.

\begin{figure}[!htb]
    \centering
    \includegraphics[width=0.99\linewidth]{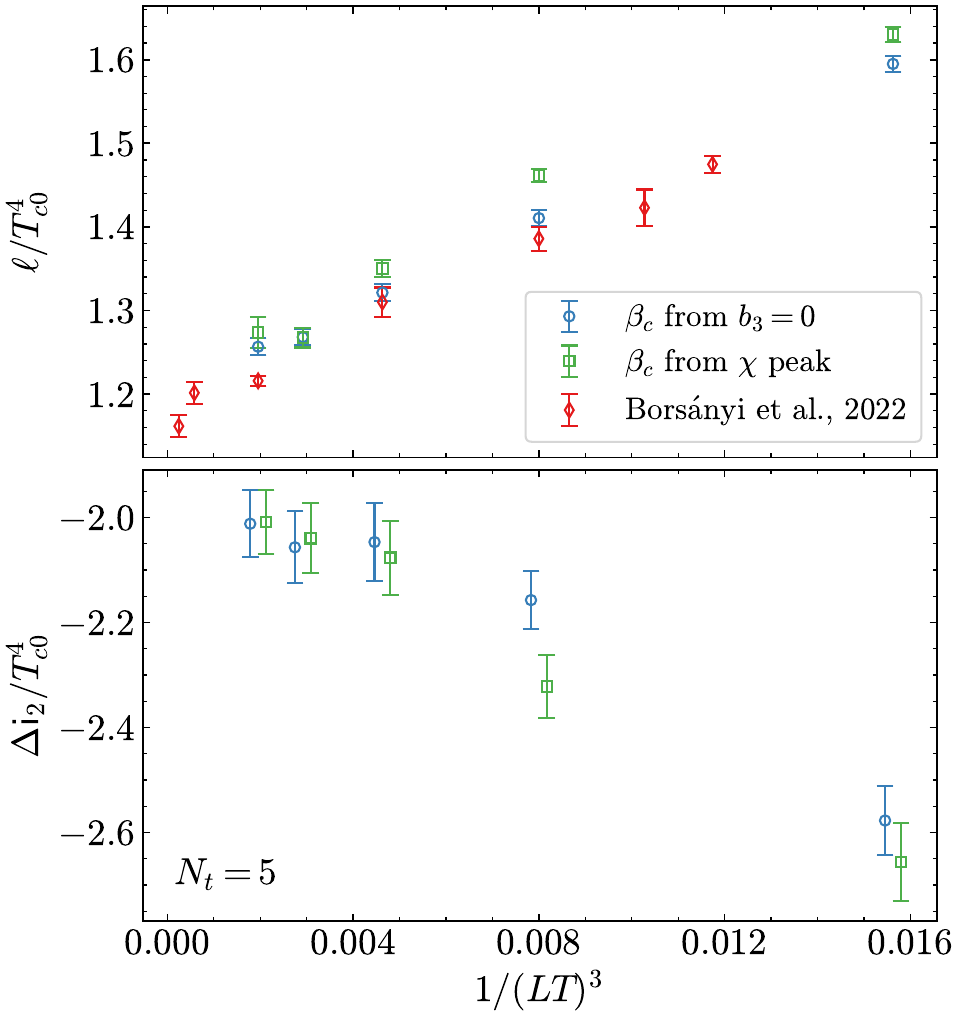}
    \caption{(top) The latent heat density $\ell$ and (bottom) the discontinuity of the specific moment of inertia $\Delta {\mathsf i}_2$ at the first-order phase transition in the lattice Yang-Mills theory at the critical temperature $T_c$ as a function of the normalized (inverse) volume $V T^3 \equiv {(L T)}^3 = (N_t/N_s)^3$. For comparison, the latent heat from Ref.~\cite{Borsanyi:2022xml} is also shown.}
    \label{fig:dI_and_di2}
\end{figure}

Figure~\ref{fig:dI_and_di2} shows the volume dependence of the discontinuities $\Delta (\epsilon - 3p) \equiv \ell$ and $\Delta \mathsf{i}_2$ at $N_t = 5$. The results from Ref.~\cite{Borsanyi:2022xml} at the same lattices are shown for comparison\footnote{In Ref.~\cite{Borsanyi:2022xml}, the condition $b_3 = 0$ is used to choose $\beta_c$.}. We used two sets of critical couplings $\beta_c$ from Ref.~\cite{Borsanyi:2022xml}: one defined from the Binder cumulant $b_3 = 0$ and another one from the Polyakov loop susceptibility peak, to estimate the systematic uncertainty associated with the choice of the critical coupling $\beta_c$ summarized in Table~\ref{tab:beta_c}. One can see that the set $b_3 = 0$ is in agreement with the results from Ref.~\cite{Borsanyi:2022xml}, while a small deviation may be associated with a systematic difference in used scale setting and in a realization of the phase splitting algorithm. The discontinuities of the trace anomaly and the specific moment of inertia demonstrate certain dependence on the lattice volume.

\begin{table}[!htb]
    \centering
    \begin{ruledtabular}
    \begin{tabular}{ccc}
    Lattice & $\beta_c$ from $b_3=0$ & $\beta_c$ from $\chi$ peak\\
    \colrule\noalign{\smallskip}
    $5\times 20^3$ & 4.16858 & 4.19998 \\
    $5\times 25^3$ & 4.19996 & 4.20069 \\
    $5\times 30^3$ & 4.20052 & 4.20090 \\
    $5\times 35^3$ & 4.20090 & 4.20111\\
    $5\times 40^3$ & 4.20110 & 4.20123 
    \end{tabular}
    \end{ruledtabular}
    \caption{Critical couplings $\beta_c$ used for simulations. The values are taken from Ref.~\cite{Borsanyi:2022xml} for all lattices except $5\times 35^3$, where the critical coupling is interpolated from $\beta_c$ at other lattice sizes. Critical couplings $\beta_c$ in the first set are defined from the Binder cumulant $b_3 = 0$, whereas values in the second set correspond to the position of the Polyakov loop susceptibility peak from multihistogram analysis (see Ref.~\cite{Borsanyi:2022xml} for details).}
    \label{tab:beta_c}
\end{table}

In the slowly rotating system, the free energy in the co-rotating reference frame~\eqref{eq_F_I} corresponds to the free energy density~\eqref{eq_f_series} represented in terms of series over the small parameter $\Omega r \ll 1$. The quadratic coefficients in these  expansions are given by the total moment of inertia $I$ and the specific moment of inertia ${\mathsf i}_2$ that, in the cylindrical geometry, are related to each other via Eq.~\eqref{eq_I_i_2}

\begin{figure}[tb]
    \centering
    \includegraphics[width=0.99\linewidth]{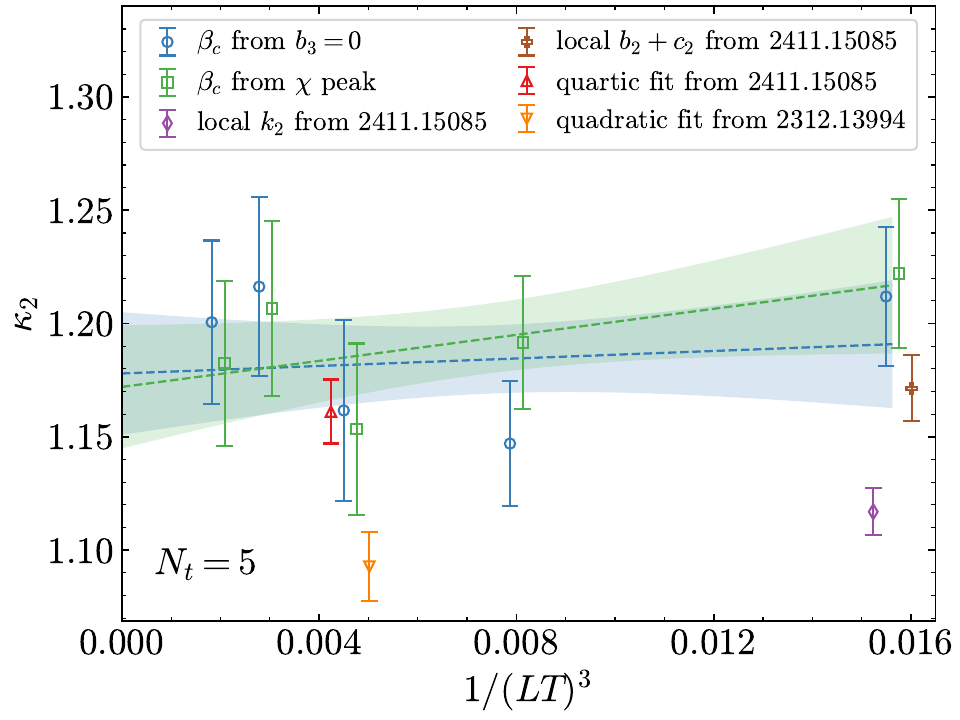}
    \caption{The curvature $\kappa_2$ of the deconfining phase transition obtained from the discontinuity of the specific moment of inertia and the latent heat density using the lattice version~\eqref{eq_kappa2_latt} of the formula~\eqref{eq_kappa2_analytical}. We show the results on the $5\times N_s^3$ lattices 
    with the spatial extensions $N_s = 20,\, 25,\, 30,\, 35,\, 40$. The critical lattice coupling $\beta_c$ is determined from the Binder cumulant $b_3$ (the blue points) and the peak of the Polyakov loop susceptibility $\chi$ (the green points), summarized in Table~\ref{tab:beta_c}. The infinite volume extrapolations are shown by the blue and green shaded regions, respectively. These results are compared with the direct numerical calculations of the curvature of the local thermal transition from Ref.~\cite{Braguta:2023iyx} (denoted as ArXiv:2312.13994) and Ref.~\cite{Braguta:2024zpi} (labeled as ArXiv:2411.15085).}
    \label{fig:kappa2_lattice}
\end{figure}

Having numerically evaluated the latent heat density~\eqref{eq_latent_anomaly} and the discontinuity in the specific moment of inertia~\eqref{eq_Delta_kappa_2} at the transition temperature, we use 
Eq.~\eqref{eq_kappa2_analytical} generalized to an arbitrary shape of the system,
\begin{align}
	\kappa_2 = - \frac{1}{2\alpha}\frac{\Delta {\mathsf i}_2}{T_{c0} \Delta s_0}\,,
    \label{eq_kappa2_latt}
\end{align}
where $\alpha$ is the geometric factor~\eqref{eq_I_i_2}. In the square lattice geometry, one has $\alpha = 2/3$. We calculate the common curvature $\kappa_2$ that governs the rotational response of both local~\eqref{eq_T_rc_Omega_slow} and global~\eqref{eq_T_bulk_Omega_slow} critical temperatures. The results for various lattice volumes are shown in Fig.~\ref{fig:kappa2_lattice}. 

First of all, Figure~\ref{fig:kappa2_lattice} demonstrates that the curvature coefficient $\kappa_2$ of the phase transition is a positive quantity. This result clearly shows that the naive Tolman-Ehrenfest picture in the rotating gluon medium does not hold (see Table~\ref{tbl_arrangement_phases}). Moreover, the numerical evaluation of the curvature $\kappa_2$ of the critical temperature using the analytical formula based on the moment of inertia~\eqref{eq_kappa2_latt} (the lattice version of Eq.~\eqref{eq_kappa2_analytical}) appears to be in very good agreement with the direct evaluation of the same coefficient in simulations of the rotating system~\cite{Braguta:2024zpi, Braguta:2023iyx}. The latter data points originate from quadratic and quartic fits of the critical temperature of a slowly rotating system, as well as the results from rational and polynomial fits in a local action approximation (we refer an interested reader to Ref.~\cite{Braguta:2024zpi, Braguta:2023iyx} for further details). The largest deviation of the curvature $\kappa_2$ predicted by our analytical formula~\eqref{eq_kappa2_latt} from a direct evaluation of Ref.~\cite{Braguta:2023iyx} is about $10\%$, which sets an uncertainty scale of systematic errors in our results.

The curvature coefficient $\kappa_2$ exhibits, within numerical uncertainties, a weak dependence on the volume in contrast to the quantities that appear in the numerator and denominator of Eq.~\eqref{eq_kappa2_latt}. We tested different methods of separating the ensembles at $\beta_c$ into the two phases and found that the associated systematic uncertainty in the ratio of the two discontinuities, $\kappa_2$, is substantially smaller than the statistical uncertainty.  Moreover, the infinite-volume extrapolations of the curvature $\kappa_2$ obtained for the set of critical temperatures obtained with the Binder cumulant $b_3$ and the Polyakov-loop susceptibility $\chi$ remarkably agree with each other within the numerical uncertainties:
\begin{align}
	\kappa^{(\inf,b_3)}_2 = 1.178(27)\,, 
    \qquad 
	\kappa^{(\inf,\chi)}_2 = 1.172(27)\,,
    \label{eq_kappa_inf}
\end{align}
confirming that systematic uncertainty of $\kappa_2$ associated with the definition of critical coupling $\beta_c$ is smaller than statistical one.
Note that while these results correspond to an infinite-volume limit, they are obtained at the finite temporal lattice size, $N_t = 5$. We expect that in the continuum limit, these results may shift by approximately $10$–$20\%$, since discretization effects of a similar magnitude were observed for the latent heat~\cite{Borsanyi:2022xml} and for the vortical curvature coefficient $\kappa_2$ in our previous study~\cite{Braguta:2024zpi}.

Concluding, we numerically confirmed, at a good quantitative level, the validity of Eq.~\eqref{eq_kappa2_analytical} that establishes the link between the rotation-induced increase of the critical temperature of the deconfinement phase transition with the existence of the negative moment of inertia in gluon plasma. 

Given that the non-perturbative phenomena in QCD are driven by the gluonic component, we are confident that our conclusion, obtained in pure gluonic plasma in Yang-Mills theory, is valid also for the transition between the hadronic phase and quark-gluon plasma in QCD. However, the thermal transition in QCD is a smooth crossover~\cite{Aoki2006} for which our analysis, based on the first-order discontinuities, cannot be applied directly.  While a detailed analysis of the QCD transition lies beyond the scope of this work, we outline in Appendix~\ref{app_crossover} a method for determining the curvature~$\kappa_2$ of the pseudocritical line in systems exhibiting a crossover. In Appendix~\ref{app_second_order} we also derive a formula for the vortical curvature~$\kappa_2$ for a case of a second-order phase transition.

\section{A negative centrifugal force}
\label{sec_centrifugal}

Let us discuss the spatial structure of gluon plasma as a function of its angular velocity. Consider the system in a cylinder of a finite but large radius with the temperature on the rotation axis chosen to be slightly above the critical bulk temperature, ${\mathsf T} \gtrsim T_{c0}$. 

\begin{figure}[tb]
    \centering
    \includegraphics[width=0.95\linewidth]{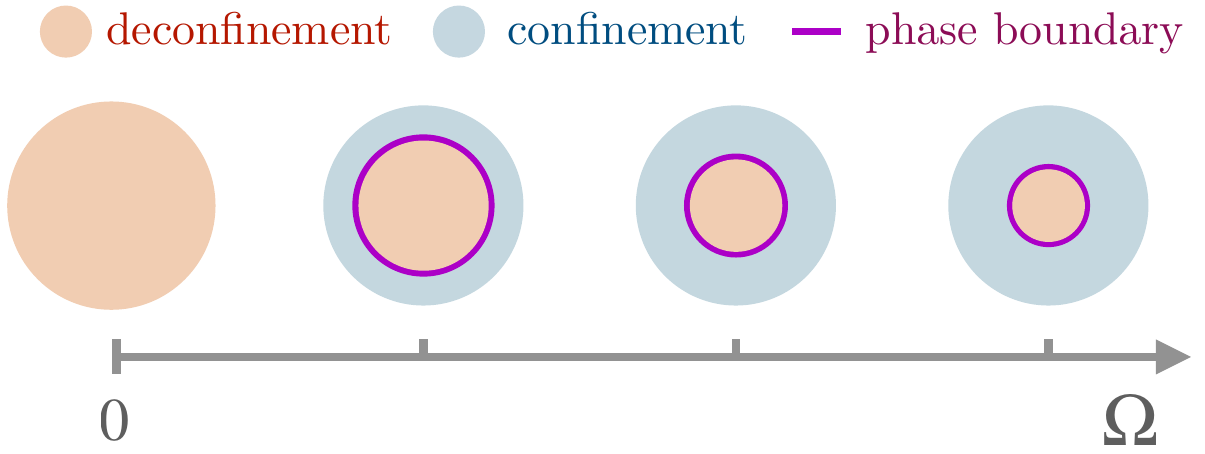}
    \caption{Spatial phase structure of gluon plasma in the plane normal to the rotation axis $\Omega$ with the on-axis temperature~${\mathsf T}$ higher than the critical temperature~$T_{c0}$ of the bulk deconfinement transition, ${\mathsf T} > T_{c0}$.}
    \label{fig_increasing_Omega}
\end{figure}

In the absence of rotation ($\Omega=0$), the entire cylinder is filled with deconfined gluon plasma, as illustrated in Fig.~\ref{fig_increasing_Omega}. Increasing the angular frequency $\Omega$ progressively drives the system into a spatially inhomogeneous mixed phase, with the confined phase emerging at the periphery and gradually shrinking toward the rotation axis. Indeed, according to Eq.~\eqref{eq_T_rc_Omega_slow}, at a fixed on-axis temperature ${\mathsf T}$, an increasing angular frequency $\Omega$ leads to the decrease of the radius $r_{\rm s}$ of the deconfined core. This picture has been numerically observed in Ref.~\cite{Braguta:2023iyx}.

In other words, the faster the gluon plasma rotates, the stronger it shrinks. This observation appears to contradict our physical intuition based on the experience with conventional rotating matter, in which the rotation produces the outward-directed centrifugal force that acts on each elementary volume of the body and leads to its radial expansion. The inward displacement of the confinement–deconfinement interface with increasing angular velocity is therefore a remarkably unconventional feature of rotating gluonic matter.

We interpret the contraction of the deconfinement region with rotation as the consequence of a negative centrifugal force acting on gluons. Below, we provide arguments that the negative centrifugal force is an expected consequence of the negative moment of inertia of the gluon plasma that occurs in the domain of temperatures above the deconfinement transition up to the supervortical temperature, $T_c < T< T_s \simeq 1.5 T_c$.

The radial  isothermal radial force per unit volume $\mathcal F$ acting on a local volume element of a fluid at a distance~$r$ from the rotation axis is
\begin{align}
	{\mathcal F}({\mathsf T};r,\Omega) = - {\biggr(\frac{\partial f({\mathsf T};r,\Omega)}{\partial r}\biggl)}_{{\mathsf T}, \Omega}\,.
    \label{eq_force_r}
\end{align}
Substituting the free energy density~\eqref{eq_f_series} in the above equation, one gets:
\begin{align}
	{\mathcal F}({\mathsf T};r,\Omega) = 2 {\mathsf i}_2({\mathsf T}) \Omega^2 r + \dots \,,
    \label{eq_force_i2}    
\end{align}
where the ellipsis denotes the subleading $O\bigl(r^3 \Omega^4\bigr)$ corrections that are negligible in a slowly rotating system.

An ordinary massive cylinder of the radius $R$, the height $L_z$ and a uniform mass density $\rho$, possesses the mass $M_{\rm cyl} = V \rho = \pi R^2 L_z \rho$ and its moment of inertia is $I_{\rm cyl} = M_{\rm cyl} R^2/2 = \pi L_z R^4 \rho/2$. The specific moment of inertia~\eqref{eq_I_i_2} is ${\mathsf i}_2 = \rho/2$. Thus, Eq.~\eqref{eq_force_i2} gives correctly the centrifugal force ${\mathcal F}_{\rm cyl} = \rho \Omega^2 r > 0$ directed outward. 

For an object such as a gluon plasma, the specific moment of inertia is negative in the temperature window above the deconfinement transition, ${\mathsf i}_2 < 0$. Therefore, the centrifugal force~\eqref{eq_force_i2} is negative as well, ${\mathcal F} < 0$. 

To understand the emergence of a negative centrifugal force, let us consider a simple argument based on the minimization of the free energy of a body rotating non-relativistically with a fixed angular velocity $\Omega$. The free energy of the body in the rotating reference frame is:
\begin{align}
	F(q) = F_0(q) - \frac{I(q)}{2} \Omega^2\,.
    \label{eq_F_example}
\end{align}
where $F_0$ is the free energy of the non-rotating body and $I$ is its moment of inertia. The parameter $q$ labels a collective coordinate that determines, for example, the shape of the body. A global minimum of the free energy~\eqref{eq_F_example} with respect to $q$ determines the ground state of the system. 

At a fixed $\Omega$, the system tends to maximize its moment of inertia $I$ since an increase in $I$ makes the second term in the free energy~\eqref{eq_F_example} lower. In realistic bodies, the energetically favorable enhancement of the moment of inertia is counter-balanced by the increase of the first, static term in the free energy~\eqref{eq_F_example}. 

\begin{figure}[tbh]
\centering
    \includegraphics[width = 0.9\linewidth]{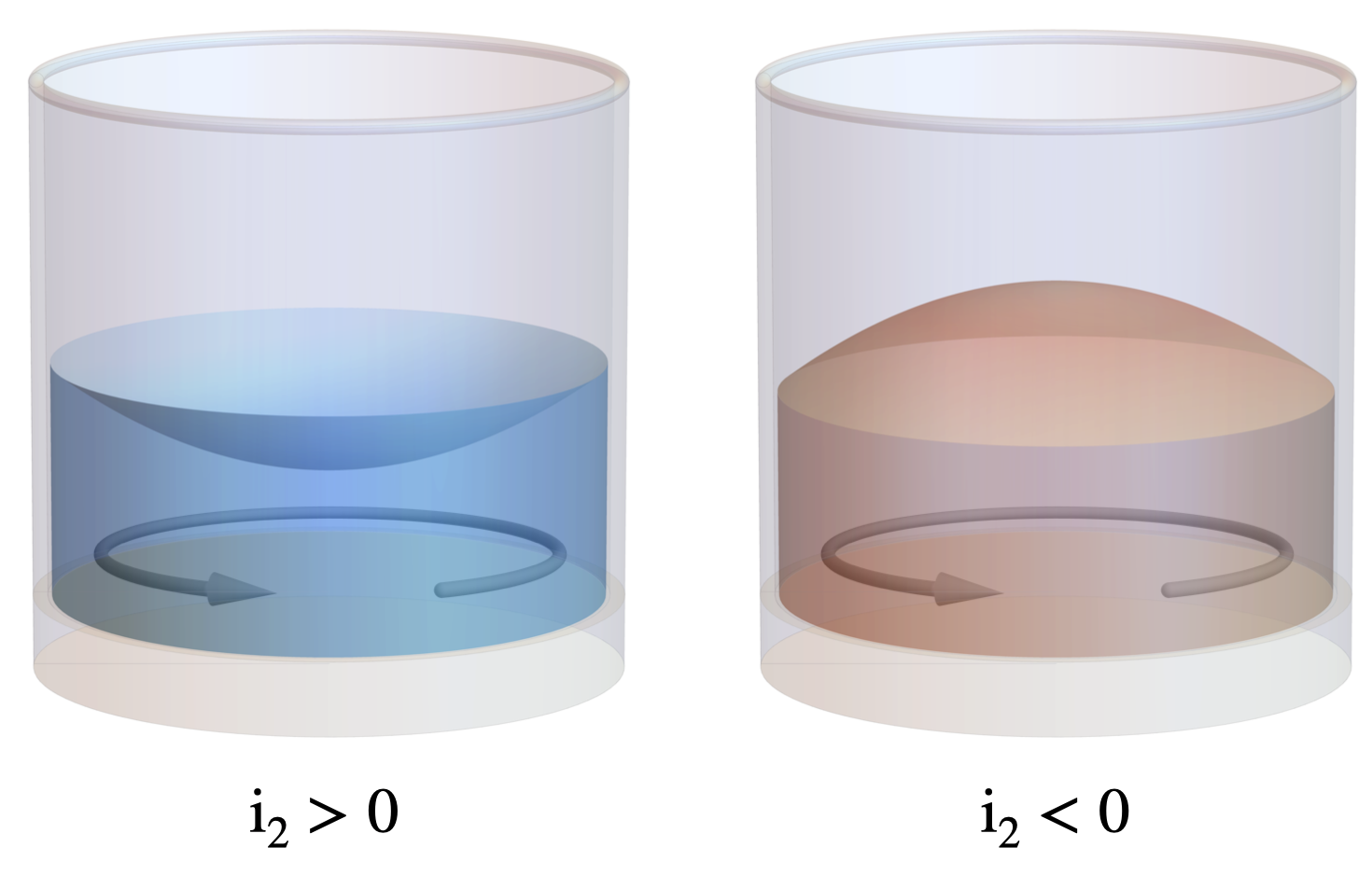}
    \caption{Illustration of the effect of a negative, inward-directed centrifugal force generated by rotation in a fluid possessing a negative moment of inertia (right) as compared to an ordinary fluid that has a positive moment of inertia (left).}
    \label{fig_deformation}
\end{figure}

A simple illustration of this mechanism is provided by water in a rotating glass. To minimize its free energy in the rotating reference frame, the liquid tends to increase its moment of inertia by redistributing its mass away from the rotation axis. This displacement gets counteracted by the gravity force and the surface tension that tends to make the surface of water flat. The competition between these energetic contributions determines the equilibrium shape of the water in a rotating glass that takes a characteristic parabolic profile presented in Fig.~\ref{fig_deformation} (left).

If an element of fluid has a negative moment of inertia, then its displacement to the outer boundary of the system would increase rather than decrease the free energy of the system. Therefore, the fluid with the negative specific moment of inertia would tend to move towards the rotation axis as it is illustrated in Fig.~\ref{fig_deformation} (right). The faster the fluid rotates, the more concentrated the fluid gets at the central region of the rotating system. This observation is consistent with the spatial behavior of the mixed inhomogeneous phase of the gluon plasma shown in Fig.~\ref{fig_increasing_Omega}. These considerations suggest that the negative moment of inertia of gluon plasma gives rise to an effective negative centrifugal force directed toward the rotation axis.

\section{Conclusions}

In our paper, we found a relation between three exotic features of the phase diagram of thermal gluon matter,
\begin{itemize}
    \item[(i)] the appearance of an inhomogeneous mixed phase with an inverted order of phases~\cite{Braguta:2023iyx, Braguta:2024zpi}, 
    \item[(ii)] the rise of the critical temperature with the angular velocity in the vortical gluon plasma~\cite{Braguta:2020biu, Braguta:2021jgn},
    \item[(iii)] the negative moment of inertia of gluonic matter above the transition temperature~\cite{Braguta:2023yjn, Braguta:2023tqz},
\end{itemize}
that have been previously found in independent first-principle simulations of lattice SU(3) Yang-Mills theory.

We demonstrated that the radial position of the spatial phase-separation interface~\eqref{eq_T_rc_Omega_slow} and the global critical temperature of the phase transition~\eqref{eq_T_bulk_Omega_slow} are both controlled by the same vortical curvature~$\kappa_2$. We derived the analytical formula that relates the vortical curvature~$\kappa_2$ to the discontinuity of the moment of inertia and the latent heat at the first-order Yang-Mills phase transition~\eqref{eq_kappa2_bulk_Omega_slow}. 

Since the moment of inertia takes negative values immediately above the phase transition temperature, the sign of the vortical curvature $\kappa_2$ takes a positive value, which explains both exotic thermodynamic features of the phase diagram (i) and (ii). We verified our formula~\eqref{eq_kappa2_bulk_Omega_slow} numerically, evaluating first
the discontinuity of the moment of inertia and the latent heat and then comparing the result with the curvature obtained independently from the radial position of the interface in rotating gluon plasma. For our lattices with the fixed time extension $N_t = 5$, the validity of our formula holds within the accuracy up to a systematic error of the order of $10\%$ in the result of Ref.~\cite{Braguta:2023iyx,Braguta:2024zpi}. The numerical value of $\kappa_2$, evaluated for two different definitions of critical coupling and extrapolated to the thermodynamic limit, is given in Eq.~\eqref{eq_kappa_inf} for the same $N_t = 5$ lattice.

We also presented analytical expressions for the vortical curvature $\kappa_2$ for a crossover transition, as in QCD, and for a second-order phase transition. The curvature is a ratio of derivatives of the moment of inertia and the specific heat for a crossover or their discontinuities for a second-order transition.

Finally, we argued that our results point out the existence of a negative centrifugal force acting on gluons and quarks in the temperature range where the moment of inertia is negative.

\begin{acknowledgments}
This work has been carried out using computing resources of the Federal collective usage center Complex for Simulation and Data Processing for Mega-science Facilities at NRC ``Kurchatov Institute'', \href{http://ckp.nrcki.ru/}{http://ckp.nrcki.ru/}, and the Supercomputer ``Govorun'' of Joint Institute for Nuclear Research. The work of VVB, EIE and AAR, which consisted of the lattice calculation of the observables used in the paper,  was supported by the Russian Science Foundation (project no. 23-12-00072 P). The work of MNC has been supported by the French National Agency for Research (ANR) within the project PROCURPHY ANR-23-CE300051-02.
\end{acknowledgments}

~\vskip 3mm
\appendix
\section{Vortical curvature $\kappa_2$ for a crossover transition}
\label{app_crossover}

Quantum Chromodynamics experiences a smooth finite-temperature crossover transition~\cite{Aoki2006}. Let us define the pseudocritical temperature $T_{{\rm pc}0}$ of a non-rotating system via the maximum of the heat capacity density $c_0 = c_0(T)$:
\begin{align}
 \left.\frac{\partial c_0(T)}{\partial T}\right|_{T= T_{\rm pc0}} =0\,, 
 \qquad 
 \left.\frac{\partial^2 c_0(T)}{\partial T^2}\right|_{T = T_{\rm pc0}} < 0\,,
 \label{eq_pc0_condition}
\end{align}
where 
\begin{align}
     c_0(T) = - T \frac{\partial^2 f_0(T)}{\partial T^2}\,,
     \label{eq_c_0_def}
\end{align}
is the heat capacity density expressed via the free energy density $f_0$ in the absence of rotation. 

In a rotating system, the local pseudocritical condition becomes
\begin{align}
 \left.\frac{\partial c_\Omega(T,r)}{\partial T}
 \right|_{T=\mathsf{T}_{\rm pc}(r,\Omega)} =0\,,
 \label{eq_pc_Omega_def}
\end{align}
where the radius-dependent pseudocritical temperature is defined in Eq.~\eqref{eq_T_rc_Omega_slow} and the local contribution to the heat-capacity density at fixed angular velocity is
\begin{align}
 c_\Omega(T,r) =-T\left(\frac{\partial^2f(T,\Omega,r)}{\partial T^2}\right)_{\Omega,r}\,.
 \label{eq_c_Omega_def}
\end{align}
Substituting the free energy density~\eqref{eq_f_series} into Eq.~\eqref{eq_c_Omega_def}, one gets:
\begin{align}
 c_\Omega(T,r)=c_0(T)+ T\, {\mathsf i}_2''(T)(\Omega r)^2+O(\Omega^4)\,.
 \label{eq_local_heat_capacity}
\end{align}
Hereafter, the primes denote the derivatives over temperature, $f' = \partial f/\partial T$, $f'' = \partial^2 f/\partial T^2$, etc.

Using Eq.~\eqref{eq_T_rc_Omega_slow}, we expand Eq.~\eqref{eq_pc_Omega_def} around $T = T_{\rm pc0}$ in the series of the angular frequency $\Omega$ and keep only terms up to the order $\Omega^2$. We find:
\begin{align}
 0= &\, c_0''(T_{\rm pc0})\kappa_2(\Omega r)^2 \nonumber\\
 &\, + \bigl[{\mathsf i}_2''(T_{\rm pc0}) + T_{\rm pc} {\mathsf i}_2'''(T_{\rm pc0})\bigr] (\Omega r)^2 + O(\Omega^4)\,,
 \label{eq_cond_intermediate}
\end{align}
where we used the condition $c_0'(T_{\rm pc0}) = 0$ of Eq.~\eqref{eq_pc0_condition}. Equation~\eqref{eq_cond_intermediate} implies the following expression of the vortical coefficient:
\begin{align}
 \kappa_2 = - \frac{{\mathsf i}_2''(T) + T\, {\mathsf i}_2'''(T)}{c_0''(T)} {\biggl|}_{T = T_{\rm pc0}} \qquad {\rm{[crossover]}}\,.
 \label{eq_kappa_crossover}
\end{align}
This coefficient determines the rotation-induced curvature of the critical temperature for the local~\eqref{eq_T_rc_Omega_slow} and global~\eqref{eq_T_bulk_Omega_slow} transitions. It is expressed via the temperature derivatives of the specific moment of inertia ${\mathsf i}_2$ and the heat capacity density $c_0$ at the pseudocritical transition temperature $T = T_{\rm pc0}$ determined by the condition~\eqref{eq_pc0_condition}. Equation~\eqref{eq_kappa_crossover} is a generalization of Eq.~\eqref{eq_kappa2_analytical} for the case of a crossover transition.

\section{Vortical curvature $\kappa_2$ for a second-order phase transition}
\label{app_second_order}

It is also straightforward to generalize the relations for the first-order~\eqref{eq_kappa2_analytical} and crossover~\eqref{eq_kappa_crossover} vortical curvatures to the case of the second-order phase transition. We follow a local version of the Ehrenfest argument~\cite{Keesom1933, Ehrenfest1933}.

A second-order phase transition is characterized by a discontinuous behavior of the heat capacity~\eqref{eq_c_0_def} at the transition temperature, $\Delta c_0(T_c) \equiv c^{\rm (deconf)}_0(T_c) -  c^{\rm (conf)}_0(T_c)\neq 0$, while the free energy and the entropy are continuous functions across the transition. Here, one should distinguish two principally different cases when the discontinuity in the heat capacity remains finite and when it diverges in the transition point (as it happens, for example, in SU(2) Yang-Mills theory~\cite{Okawa1988}).

Here, we consider the case of a second-order transition with a finite discontinuity of the heat capacity, $\Delta c_0(T_c) < \infty$. We use the $\Omega r$-series for the local free energy~\eqref{eq_f_series_i2} to express the entropy density in each phase ($\alpha = {\rm conf},\, {\rm deconf}$) as follows:
\begin{align}
	s^{(\alpha)}({\mathsf T},\Omega, r) \equiv &\, - {\left(\frac{\partial f^{(\alpha)}({\mathsf T},\Omega, r)}{\partial T}\right)}_{\Omega,r} \label{eq_s_alpha} \\
    = &\, s_0^{(\alpha)}({\mathsf T}) + \frac{\partial {\mathsf i}_2^{(\alpha)}({\mathsf T})}{\partial {\mathsf T}} (\Omega r)^2 + O\bigl((r\Omega)^4\bigr)\,, \nonumber
\end{align}
In the vicinity of the phase transition, the entropy can be represented as a series over the temperature variation $\delta T = T - T_c$ at the appropriate side of each phase:
\begin{align}
	s_0^{(\alpha)}(T) = s_0^{(\alpha)}(T_c) + \frac{c_0^{(\alpha)}(T_{c})}{T_c} \delta T + O(\delta T^2)\,.
    \label{eq_s0_alpha}    
\end{align}

The effect of rotation on the transition temperature can be found from the condition that the local entropy density is continuous at the second-order transition:
\begin{align}
	s^{{\rm (conf)}}({\mathsf T},\Omega, r) = s^{{\rm (deconf)}}({\mathsf T},\Omega, r)\,.
    \label{eq_s_condition}
\end{align}
We substitute the entropy density~\eqref{eq_s_alpha} for each phase into the continuity condition~\eqref{eq_s_condition}. Next, we use the $\Omega r$-series for the on-axis temperature~\eqref{eq_T_rc_Omega_slow} and expand then the first term at each side of Eq.~\eqref{eq_s_condition} according to Eq.~\eqref{eq_s0_alpha}. Keeping all terms up to $(\Omega r)^2$ order and using the continuity of the entropy across the transition for a non-rotating system, $s_0^{{\rm (conf)}}(T_c) = s_0^{{\rm (deconf)}}(T_c)$, we arrive at the following expression for the vortical curvature:
\begin{align}
	\kappa_2 = - \frac{\Delta {\mathsf i}_2'(T_{c0})}{\Delta c_0(T_{c0})} T_{c0} 
    \qquad {\rm {[2^{nd}\ order]}}\,.
\end{align}

\bibliography{references}

\clearpage

\end{document}